\documentclass[preprint,3p,12pt, authoryear
]{elsarticle}

\journal{Preventive Veterinary Medicine}
\usepackage[T1]{fontenc}
\usepackage{mathtools}

\usepackage{booktabs}
\usepackage{array}
\usepackage{tabularx}
\usepackage{longtable}
\newcolumntype{L}[1]{>{\raggedright\arraybackslash}p{#1}}
\usepackage{threeparttable} 

\usepackage{graphicx}
\usepackage{float}
\usepackage{pdflscape}
\usepackage{multirow}

\usepackage[symbol]{footmisc}
\usepackage{enumitem}
\usepackage{changepage}
\usepackage{xcolor}
\usepackage{placeins}
\usepackage{appendix}
\usepackage{lineno}

\usepackage[hidelinks]{hyperref}

\biboptions{authoryear} 
\usepackage{booktabs}
\usepackage{siunitx} 
\usepackage{caption}

\usepackage[ruled,vlined]{algorithm2e}

\begin{document}

\begin{frontmatter}

\title{Epidemiological effectiveness and economic impact of reorganization of farm-visiting vehicle movements using a rerouting strategy and enforcing cleaning events}

\author[1]{Jason A. Galvis} 
\author[1]{Gustavo Machado\corref{cor2}}
\ead{gmachad@ncsu.edu}

\cortext[cor2]{Corresponding Author.}

 \affiliation[1]{organization={Department of Population Health and Pathobiology},
             addressline={North Carolina State University}, 
             city={Raleigh},
             state={NC},
             country={USA}}
        
\begin{abstract}
Vehicle movements, including cabs and trailers, play an important role in spreading swine diseases, including porcine reproductive and respiratory syndrome (PRRS) and porcine epidemic diarrhea (PED). While vehicle cleaning and disinfection (C\&D) is critical for reducing transmission risk, additional mitigation strategies, such as rerouting pigs or feed by selecting lower-risk vehicles, may further reduce disease spread. However, the logistical and economic costs associated with rerouting strategies remain poorly quantified. We evaluated a vehicle rerouting strategy across observed vehicle movements from one swine production system to assess its epidemiological and economic impacts. The study integrated data from 2552 farms, PRRS and PED outbreak records, pig movements, and Global Positioning System (GPS) data, including vehicle position and timing information, for vehicles transporting pigs and feed between January 1, 2025, and January 30, 2026. Using GPS data, we reconstructed vehicle visits to farms, C\&D stations, feed mills, and slaughterhouses over time. We simulated vehicle shipment scenarios under decision rules that incorporated farm disease status, network connectivity, and travel distance, enforced C\&D after each shipment, and compared the simulated movements with observed vehicle movements. We implemented the rerouting strategy for vehicle movements from January 1 to 30, 2026, and evaluated its effectiveness in reducing disease spread by simulating PRRS and PED spread over that period. In parallel, we estimated the economic cost associated with rerouting and C\&D visits. Rerouting reduced the median number of contacts between positive and negative farms by up to 97\% for some vehicle roles and reduced the median number of simulated PRRS cases by approximately 6 to 9\% and PED cases by 6 to 12\% over one month (p < 0.05). However, total costs for rerouting combined with C\&D visits were 244\% higher than under the observed vehicle movements, with fuel costs showing the largest increase (764\%). Overall, vehicle rerouting combined with enforced C\&D reduced vehicle-associated transmission risk and simulated PRRS and PED incidence, but the additional costs associated with enforcing C\&D between each farm visit may limit broad implementation. Nevertheless, the risk-ranking score developed for the rerouting strategy could be used independently as a practical decision-support and surveillance tool for swine companies that already collect vehicle GPS data, helping transportation divisions assess vehicle-associated infection risk, select lower-risk vehicles for scheduled shipments, and identify situations in which targeted C\&D may be warranted.


\end{abstract}


\end{frontmatter}


\section*{Introduction}

Similar to pig movements between farms, vehicle movements, including vehicle cabs (i.e., motorized units such as truck cabs and passenger vehicles) and trailers, have been associated with the transmission of infectious swine diseases such as porcine reproductive and respiratory syndrome (PRRS), porcine epidemic diarrhea (PED), and African swine fever (ASF) \citep{yoo_transmission_2021, galvis_modelling_2022, vanderwaal_role_2018, martinez_truck_2025}. Given the highly vertical structure of the U.S. swine production system, vehicles frequently visit multiple farms within short time intervals. These vehicles may have previously visited infected farms or contaminated facilities such as slaughterhouses, potentially exposing the vehicle's exterior components (e.g., tires and fenders) and interior surfaces (e.g., floor mats) to infectious pathogens \citep{parker_evaluation_2025, dee_mechanical_2002, bartolome_environmental_2025}. Consequently, vehicles can act as mechanical vectors, facilitating pathogen dissemination across many farms \citep{galvis_role_2024, picasso-risso_disentangling_2023, prezioso_network_2025}. In the United States, PRRS and PED generate substantial economic losses for the swine industry \citep{schulz_assessment_2015, weng_economic_2016, neumann_assessment_2005, nathues_cost_2017}. Therefore, reducing transmission associated with vehicle movements could meaningfully decrease these economic impacts \citep{vanderwaal_role_2018, galvis_modelling_2022}. Identifying effective disease prevention strategies and evaluating their economic feasibility is essential to support practical implementation within routine swine production operations.

A previous study evaluating the redistribution of contacts between vehicles and farms, also referred to as a rerouting strategy, demonstrated that this approach can reduce contacts between disease-positive and disease-negative farms and potentially limit disease spread by promoting a more segregated vehicle-mediated contact network \citep{galvis_mitigating_2025}. This redistribution strategy was also combined with mandatory cleaning and disinfection (C\&D) after each vehicle shipment, proposed to compensate for the limited effectiveness of C\&D, which, according to previous studies, may be lower than 40\% for vehicles transporting animals and below 12\% for vehicles transporting feed \citep{parker_evaluation_2025, parker_evaluation_2025_b}. At these effectiveness levels, a proportion of vehicles remain contaminated and continue to pose a transmission risk \citep{galvis_role_2024}. Combining increased C\&D frequency and improved C\&D effectiveness with rerouting strategies further enhanced the epidemiological impact of both interventions \citep{galvis_mitigating_2025}. However, these combined measures also increased vehicle travel distances, raising transportation costs \citep{galvis_mitigating_2025}.

The economic impact of disease outbreaks can be substantial. A PED outbreak in a 700-sow farm has been estimated to result in losses of approximately \$300,000 USD, corresponding to about \$429 per sow when herd closure was used as the primary intervention \citep{weng_economic_2016}. Similarly, the annual economic burden of PRRS versus considering the U.S. population free of PRRS has been estimated at 380.8 million USD in the breeding phase and 819.4 million USD in the growing phase, equivalent to approximately \$192 per sow in the U.S. breeding-female inventory \citep{osemeke_economic_2025}. Assuming proportional scaling and a median sow-farm capacity of 2,600 sows \citep{fleming_enhancing_2025}, the potential economic impact could be approximately \$1.1 million for a PED outbreak and approximately \$500,000 in annual PRRS-related losses per farm. Although these values are extrapolations and should be interpreted cautiously, they illustrate the substantial economic benefits that could result from effective disease-prevention strategies. Therefore, if rerouting and enhanced C\&D protocols reduce PED and PRRS transmission without imposing prohibitive operational costs, they could represent economically valuable strategies for broader implementation across swine production systems.

To reduce the PRRS and PED spread in the U.S. swine industry, we developed a rerouting strategy that redistributes vehicle movements among farms based on a risk-ranking score and selects vehicles with a lower probability of disease propagation using a methodology derived from our previous study \citep{galvis_mitigating_2025}. However, two important questions remain unresolved: can this approach effectively reduce disease transmission, and if so, do the economic benefits outweigh the associated implementation costs? In this study, we evaluated the cost-benefit of the rerouting strategy for PRRS and PED transmission in one U.S. swine production system. Here, we quantified the costs associated with increased C\&D events and increased travel distances resulting from rerouted vehicles, and assessed PRRS and PED transmission under observed and rerouted movement scenarios using a simulation model.

\section*{Methodology}

\subsection*{Data}
We collected commercial swine farm-level data from 2.552 farms across 20 swine companies in six contiguous U.S. states. For each farm, we obtained the unique identification, farm type, and farm capacity (the number of pigs that can be housed). In addition, we collected the perimeter area of each barn, referred to as the line of separation (LOS) (Supplementary Material File 1: Figure S1), using the Rapid Access Biosecurity application (RABapp™)\citep{fleming_enhancing_2025}. The LOS data were obtained from farm maps included in enhanced on-farm Secure Pork Supply (SPS) biosecurity plans \citep{machado_rapid_2023}, which are part of an initiative to improve business continuity by helping swine producers implement robust biosecurity measures \citep{fleming_enhancing_2025}. We collected metadata describing the fleet of 1634 vehicle cabs (e.g., truck cabs) and 2166 trailers operated by two swine companies, including vehicle identification and working role: feed (vehicles assigned to feed transport), pig (vehicles assigned to pig transport between farms), and market (vehicles assigned to pig transport to slaughterhouses). We also collected global positioning system (GPS) records from vehicle cabs and trailers operated by these two swine companies. We collected these records every five seconds between January 1, 2025, and January 30, 2026. Each GPS record includes the vehicle identification, date, time, speed, latitude, longitude, and external temperature for vehicle cabs. In addition to trailer data, we obtained raster temperature data from Google Earth Engine at a spatial resolution of 1 km$^2$ \citep{abatzoglou_development_2013}, which was used to assign environmental temperature values to trailer locations during movements \citep{galvis_role_2024}. In addition, we collected the centroid coordinates and perimeter area from 37 swine companies' own clean stations (CCS) and 32 slaughterhouses serving these two companies. We collected 34140 pig movement records from January 1, 2025, to January 30, 2026, for premises from 14 swine companies, including the two companies from which we obtained vehicle GPS data. These pig movement records include origin and destination farm identifiers, date, and number of animals transported. For PRRS and PED outbreak records, we obtained reports from swine commercial companies from January 1, 2020, to January 30, 2026 \citep{fleming_enhancing_2025}. Each PRRS and PED outbreak record contains the farm's unique identification and the reported date.

\subsection*{Vehicle visit events}

We defined a premises visit as a risk event in which a vehicle cab or trailer could introduce PRRS and/or PED. A visit was registered when a vehicle's GPS tracking system registered a geolocation within 50 meters of any premises' barn(s) (Supplementary Material File 1: Figure S1). This buffer threshold was based on the typical length of swine transportation vehicles \citep{whiting_minimum_2024}. Additionally, we considered only stops lasting at least 1 minute within a 50-meter radius, excluding transient movements (i.e., brief pass-through events in which a vehicle entered the 50-meter buffer but stopped for less than one minute). Similarly, we define a facility visit (i.e., feed mills, slaughterhouses and C\&D) event if a vehicle's GPS tracking system registered a geolocation within a facility perimeter area.

\subsection*{Vehicle working role}

Through the analysis of vehicle visits, we found that some vehicle cabs visited facility types that did not correspond to their assigned working role. For example, vehicle cabs designated for transporting pigs between farms also visited feed mills, and similar patterns were observed for other vehicle cab roles. Although companies reported that each vehicle cab had a defined working role, we could not confirm whether these assignments remained consistent over time. Therefore, we increased the flexibility of vehicle-cab working-role classifications by allowing each vehicle cab to have two possible roles: primary and secondary. The primary working role corresponded to the classification provided by the company, whereas the secondary working role was assigned based on the historical pattern of facility visits made by each vehicle. For instance, a vehicle cab classified by the company as a feed vehicle could also receive a secondary working-role classification for transporting pigs between farms or pigs to market. For this secondary working role, vehicle cabs with a higher proportion of visits to feed mills than slaughterhouses and C\&D stations were classified as feed. Vehicle cabs with a higher proportion of visits to slaughterhouses and C\&D stations than feed mills were classified as market. Vehicle cabs with no visits to both feed mills and slaughterhouses were classified as used in the transportation of pigs between farms. For trailers, we used a single working-role classification, corresponding to the primary role provided by the companies. However, this information was unavailable for 12.5\% of trailers (271 trailers). For trailers with missing working-role information, we inferred the role from their historical facility-visit patterns using the same classification criteria applied to determine the secondary working role of vehicle cabs.

\subsection*{Between-farm vehicle contact network}

We assumed that vehicles became potentially contaminated after visiting a farm's barn \citep{dee_mechanical_2002, bernini_when_2019}, with the possibility of carrying infectious material to farms later visited in the route. To represent these vehicle contact events, we computed the sequence of farm-to-farm contacts made by each vehicle in chronological order and defined these contacts as edges ($E$) in each vehicle's temporal network. We assigned each edge a weight ($E_w$) that represented the estimated stability of the virus on the vehicle surface. Here, we estimated $E_w$ for PRRS and PED, assuming that $E_w$ decayed over time according to an exponential decay process, with faster degradation at higher temperatures (Supplementary Material File 1: Figure S2). $E_w$ ranged from 1 (high virus stability) to 0 (no virus stability). For negligible edge probabilities, we set $E_w$ to 0 when it is below 0.001 to improve computational efficiency.

We also applied a virus-specific maximum infectious time threshold. Once the elapsed time between farm contacts exceeded this threshold, we considered the corresponding edge unable to contribute to infection risk, even when the calculated $E_w$ remained greater than 0.001 (Supplementary Material File 1: Table S1). Previous experimental evidence supports this assumption, as the detection of PED viral RNA on vehicle surfaces does not necessarily indicate that sufficient viable virus remains to cause infection \citep{parker_evaluation_2025_b}. Parker et al. detected viral RNA using reverse transcription–quantitative PCR in samples collected from contaminated vehicle surfaces and exposed naïve pigs to these samples to assess infectivity. However, not all RNA-positive samples caused infection, suggesting that viral integrity or infectious dose may decline over time despite continued RNA detection \citep{parker_evaluation_2025_b}. To capture this outcome, in addition to the virus stability exponential decay, we set a maximum infectious time threshold. This threshold assumes that even if viral RNA remained detectable on vehicle surfaces, the virus may no longer retain sufficient integrity or concentration to cause infection. Reference values for virus stability decay and infectious time thresholds are provided in Supplementary Material File 1: Figure S2 and Table S1.

We simulated C\&D effectiveness as the proportion of vehicles successfully disinfected after visiting a CCS. To identify vehicles contacting a CCS, we defined a visit as a complete stop (0 km/h) within 50 meters of a CCS perimeter area, lasting at least 60 minutes for feed truck cabs, and 45 minutes for other vehicles  \citep{parker_evaluation_2025}. Based on previous estimates \citep{parker_evaluation_2025_b}, we assumed C\&D effectiveness of 13\% for vehicle cabs independent of working role. For trailers, we assumed effectiveness values of 13\% for feed transport, 40\% for pig transport between farms, and 80\% for pig transport to market \citep{parker_evaluation_2025_b}. Ultimately, we reconstructed the between-farm vehicle movement network to account for the effects of C\&D.

\begin{algorithm}[H]
\caption{Vehicle scoring algorithm for shipment rerouting}
\label{alg:vehicle_scoring}
\small

\KwIn{Candidate vehicle $v$}
\KwOut{Vehicle score $S_v$}

\If{vehicle $v$ has no working-status records}{
    $S_v \leftarrow 1$\;
    \Return{$S_v$}\;
}

\If{ASF-related condition is triggered}{
    $S_v \leftarrow 2$\;
    \Return{$S_v$}\;
}

\If{shipment cannot be completed within the acceptable time}{
    $S_v \leftarrow 3$\;
    \Return{$S_v$}\;
}

$Busy \leftarrow$ vehicle is currently working\;

$Disease \leftarrow$ PRRS or PED disease-spread risk is detected\;

$Cleaned \leftarrow$ vehicle underwent C\&D after its last shipment\;

$Community \leftarrow$ vehicle connects different network communities
for ASF, PRRS, or PED\;

Assign $S_v$ according to Table~\ref{tab:vehicle_scores}\;

\Return{$S_v$}\;

\end{algorithm}

\begin{table}[H]
\centering
\caption{Vehicle scoring rules according to working status, disease-spread
risk, cleaning and disinfection (C\&D), and network community status.}
\label{tab:vehicle_scores}
\small

\begin{minipage}[t]{0.48\textwidth}
\centering
\textbf{A. Vehicle currently busy}

\vspace{0.2cm}

\begin{tabular}{cccc}
\toprule
Disease & C\&D & Community & Score \\
\midrule
Yes & No  & Yes & 4  \\
Yes & No  & No  & 5  \\
Yes & Yes & Yes & 6  \\
Yes & Yes & No  & 7  \\
No  & No  & Yes & 10 \\
No  & Yes & Yes & 11 \\
No  & No  & No  & 12 \\
No  & Yes & No  & 13 \\
\bottomrule
\end{tabular}

\end{minipage}
\hfill
\begin{minipage}[t]{0.48\textwidth}
\centering
\textbf{B. Vehicle currently free}

\vspace{0.2cm}

\begin{tabular}{cccc}
\toprule
Disease & C\&D & Community & Score \\
\midrule
Yes & No  & Yes & 8  \\
Yes & No  & No  & 9  \\
Yes & Yes & Yes & 14 \\
Yes & Yes & No  & 15 \\
No  & No  & Yes & 16 \\
No  & Yes & Yes & 17 \\
No  & No  & No  & 18 \\
No  & Yes & No  & 19 \\
\bottomrule
\end{tabular}

\end{minipage}

\end{table}

\subsection*{Vehicle rerouting}

We scored all vehicles before each shipment using a decision tree composed of six rules that considered the vehicle’s current status (e.g., whether the vehicle was available for work or inactive), the time required to initiate the shipment, the disease status of farms visited by the vehicle during the previous 30 days, the disease status of the destination farm for the upcoming shipment, records of C\&D events after the last shipment, and whether the shipment would create connections between farms belonging to different network communities(Additional details about these rules are available in Supplementary Material File 1: Table S2). Based on these conditions, vehicles received a score ranging from 1 to 19 (Algorithm \ref{alg:vehicle_scoring} and Table \ref{tab:vehicle_scores}). To facilitate the score interpretation, we provided a detailed decision tree diagram available in Supplementary Material File 2. After scoring all vehicles within a company, we ranked them from 1 to the total number of available vehicles in that company. The ranking was based on both the assigned score and the time required to initiate the shipment, prioritizing vehicles with higher scores and shorter shipment initiation times.

\subsection*{Vehicle simulated movement}

For each shipment observed in our database, we select the vehicle with the best ranking (rank = 1) to complete it. We simulated vehicle movements between facilities in chronological order, following the operational logic of each shipment type, using the shortest route estimated with the Open Source Routing Machine (OSRM) \citep{giraud_osrm_2022}. For example, feed shipments followed the sequence: visit feed mill to load feed → visit farm to unload feed → visit cleaning station for C\&D → parking. Pig shipments between farms followed the sequence: visit origin farm to load pigs → visit destination farm to unload pigs → visit cleaning station for C\&D → parking. Market shipments followed the sequence: visit origin farm to load pigs → visit slaughterhouse to unload pigs → visit cleaning station for C\&D → parking. We assumed vehicles parked at the same location where C\&D was conducted. For each simulated movement, we collected the trip start and end times, as well as the latitude and longitude coordinates corresponding to the vehicle's shortest route.

\subsection*{Rerouting cost}

We estimated the cleaning and travel costs associated with vehicles selected to complete shipments under the rerouting strategy. For cleaning costs, a participating company provided estimates that included an hourly wage of \$18 USD for personnel responsible for vehicle cleaning and disinfection, and an approximate cost of \$80 USD in materials and supplies required per cleaning event, regardless of vehicle (i.e., vehicle cab or trailer). For travel costs, vehicle driver wages ranged from \$26 to \$35 USD per hour; we considered the averages. Based on the vehicle cab model and maker, we collected information on maintenance costs (\$ USD per kilometer) and average fuel consumption and fuel cost (\$ USD per kilometer). Vehicle maintenance and fuel consumption were collected from vehicle dealership websites (Supplementary Material File 3), while fuel costs were estimated by cross-referencing the total diesel consumption with historical weekly U.S. diesel prices reported by the U.S. Energy Information Administration (EIA) (https://www.eia.gov/). 

The cost of each vehicle C\&D event was calculated as:

\begin{equation}
C_{clean,i} = (W_{clean} \times T_{clean,i}) + M_{clean}
\end{equation}

where \(C_{clean,i}\) represents the cost of cleaning event \(i\), \(W_{clean}\) is the hourly wage for cleaning personnel (\$18 USD/hour), \(T_{clean,i}\) is the duration of the cleaning event in hours, and \(M_{clean}\) is the fixed material and supply cost per cleaning event (\$80 USD). The total cleaning cost per vehicle was calculated as:

\begin{equation}
C_{clean,vehicle} = \sum_{i=1}^{n} C_{clean,i}
\end{equation}

where \(n\) corresponds to the total number of C\&D events performed by the vehicle.

The travel cost associated with each simulated movement was calculated as:

\begin{equation}
C_{travel,j} =
(W_{driver} \times T_{travel,j}) +
(D_j \times M_{km}) +
\left(D_j \times F_{km} \times 1.25\right)
\end{equation}

where \(C_{travel,j}\) represents the travel cost for movement \(j\), \(W_{driver}\) is the hourly wage of the truck driver, \(T_{travel,j}\) is the trip duration in hours, \(D_j\) is the travel distance in kilometers, \(M_{km}\) is the maintenance cost per kilometer, and \(F_{km}\) is the baseline truck-cab fuel cost per kilometer. Because each vehicle cab was assumed to transport a trailer during every movement, the baseline fuel cost per kilometer was increased by 25\% for all simulated movements to account for the additional fuel consumption associated with the trailer's added weight \citep{franzese_effect_2011}. We assigned fuel costs to the vehicle cab and did not count the trailer separately. The total travel cost per vehicle cab was calculated as:

\begin{equation}
C_{travel,vehicle} = \sum_{j=1}^{m} C_{travel,j}
\end{equation}

where \(m\) corresponds to the total number of simulated movements for a specific vehicle.

Finally, the overall operational cost per vehicle was estimated as the sum of cleaning and travel costs:

\begin{equation}
C_{vehicle} = C_{clean,vehicle} + C_{travel,vehicle}
\end{equation}

\subsection*{PRRS and PED transmission model}

We used a stochastic disease transmission model previously developed to simulate the spread of swine diseases between farms through three different farm infection statuses (Susceptible-Infected-Outbreak) and multiple transmission routes \citep{galvis_modeling_2022, galvis_modelling_2022}. The model incorporated 11 transmission pathways: direct pig movements between farms, indirect contacts through vehicle cabs movements (transporting pig between farms, pigs to market, feed and undefined), indirect contacts through trailer movements (transporting pig between farms, pigs to market and feed), local transmission between nearby farms, and re-break events associated with farms with a previous history of infection \citep{galvis_modeling_2022, galvis_modelling_2022}. We modeled pig movement transmission using temporally reconstructed shipment networks connecting origin and destination farms. Vehicle-mediated transmission included both vehicle cabs and trailers, where contaminated vehicles could transmit infection between farms based on sequential farm visits and pathogen survival. Local transmission accounted for spatial spread between neighboring farms as a function of geographic distance, while re-break transmission represented the probability of reinfection in farms with previous outbreaks. Additional details regarding the mathematical structure, assumptions, and implementation of the transmission model are available in \citep{galvis_modeling_2022, galvis_modelling_2022, galvis_modelling_2022a}.

We calibrated the model to reproduce the temporal and spatial dynamics of observed PRRS and PED outbreaks in U.S. swine production systems. We calibrated the model by comparing simulated and observed outbreak patterns over time and space using weekly outbreak counts across all production types and the weekly geographic distribution of sow farm outbreaks. We evaluated multiple parameter combinations and selected the best-fitting parameter sets based on their ability to maximize agreement between simulated and observed outbreaks. Spatial predictive performance was assessed using sensitivity and the area under the curve (AUC), calculated from outbreak probabilities across 10 km$^2$ spatial grid cells where farms were located \citep{galvis_modeling_2022, galvis_modelling_2022, galvis_modelling_2022a}.

\subsection*{Simulated scenarios and outputs}

Vehicle movement data were collected from two swine companies in the same region; however, the rerouting methodology was implemented for only one company. Data from both companies were included when evaluating disease transmission dynamics at the regional level, whereas only data from the selected company were used to implement and evaluate the vehicle rerouting strategy.

The simulated scenarios followed a three-step framework. First, we performed 1000 simulations of PRRS and PED transmission from January 1, 2025, to December 31, 2025, to capture underlying between-farm disease transmission dynamics over one year and identify infected farms not reported by the swine companies before applying the vehicle rerouting \citep{galvis_modelling_2022, galvis_modeling_2022}. Based on these simulations, farms with a model-estimated probability of infection greater than 30\% on December 31, 2025, were classified as likely infected. This threshold was selected arbitrarily to identify farms estimated to be infected in more than 30\% of the simulations. These farms were then combined with the farms reported as infected by the company between January 1, 2025, and December 31, 2025. This combined set of farms was defined as the initial PRRS and PED cases for the subsequent simulations. Second, we implemented the rerouting strategy and simulated new vehicle movements for one swine production company in the eastern United States over a one-month period, from January 1, 2026, to January 30, 2026. January was selected because it represented a time of high PRRS and PED transmission in the U.S. \citep{galvis_modelling_2022, galvis_modelling_2022, makau_postepidemic_2024, arruda_time-series_2018}. The infectious status of farms at the beginning of this period was based on the PRRS and PED initial cases identified in the first step. The rerouting strategy was applied to vehicle cabs and trailers transporting feed, pigs between farms, and pigs to slaughterhouses (market). Vehicle-cab and trailer movements were rerouted independently. Therefore, the model did not explicitly preserve the pairing between a specific vehicle cab and a specific trailer during a trip, and treated cab and trailer movements as separate processes. Third, we evaluated the contact between farms with positive and negative PRRS or PED status, and simulated disease spread from January 1, 2026, to January 30, 2026, using both the observed and rerouted vehicle movement scenarios for benchmarking.

Based on this framework, we estimated the total costs associated with vehicle rerouting and C\&D enforcement. These costs included C\&D events for vehicle cabs and trailers and travel-related costs for vehicle cabs under both the observed and rerouted movement scenarios. We then compared the number of farms infected with PRRS and PED between the observed and rerouted vehicle movement scenarios using a Mann–Whitney U test, with comparisons conducted separately by vehicle type and farm production type.

All data processing and statistical analyses were performed using R version 4.2.3 and RStudio version 2024.4.2.764.1 \citep{r_core_team_r_2023, posit_team_rstudio_2024}.

\section*{Results}

\subsection*{Initial PRRS and PED farm conditions}

The PRRS and PED transmission model calibration showed that more than 95\% of the weekly reported outbreaks fell within the simulated confidence intervals (Supplementary Material File 1: Figures S3 and S4), and the spatial fit showed median AUC values of 0.74 (IQR: 0.7 to 0.8) for PRRS and 0.81 (IQR: 0.8 to 0.9) for PED. In addition, pig movements and local transmission were major drivers of both pathogen spread (Table \ref{tab:transmission_contribution} and Supplementary Material File 1: Figures S5 and S6). For PRRS, pig movements accounted for a median cumulative contribution ranging from 30.3\% in sow farms to 60.1\% in nursery farms, whereas for PED, the contribution ranged from 14.0\% in sow farms to 39.8\% in nursery farms. Similarly, local transmission accounted for a median cumulative contribution ranging from 28.5\% in sow farms to 31.6\% in finisher farms for PRRS, and from 43.2\% in sow farms to 56.5\% in finisher farms for PED. Overall, vehicle cab and trailer movements contributed between 0\% and 18.6\% to PRRS and PED transmission (Table \ref{tab:transmission_contribution}). Among vehicle-related routes, feed-transporting trailers contributed 2.0\% to 12.2\% to PRRS and 2.1\% to 17.6\% to PED. Vehicle cabs transporting pigs contributed 3.0\% to 12.7\% to PRRS and 3.4\% to 18.6\% to PED. All other vehicle cab and trailer movement networks individually contributed less than 1\% to overall disease transmission (Table \ref{tab:transmission_contribution} and Supplementary Material File 1: Figures S5 and S6).

\begin{table}[htbp]
\centering
\caption{Relative contribution of transmission routes to PRRS and PED transmission by swine production type. Values are presented as median percentage contribution with the interquartile range.}
\label{tab:transmission_contribution}

\resizebox{\linewidth}{!}{%
\begin{tabular}{lcccccc}
\toprule
& \multicolumn{2}{c}{\textbf{Finisher}}
& \multicolumn{2}{c}{\textbf{Nursery}}
& \multicolumn{2}{c}{\textbf{Sow}} \\
\cmidrule(lr){2-3}
\cmidrule(lr){4-5}
\cmidrule(lr){6-7}

\textbf{Transmission route}
& \textbf{PRRS}
& \textbf{PED}
& \textbf{PRRS}
& \textbf{PED}
& \textbf{PRRS}
& \textbf{PED} \\
\midrule

Pig movement
& 35.1 (21.3--46.1)
& 19.4 (6.3--29.5)
& 60.1 (48.1--68.5)
& 39.8 (14.5--46.2)
& 30.3 (19.6--43.5)
& 14.0 (6.0--23.2) \\

Rebreak
& 0.0 (0.0--0.0)
& 0.0 (0.0--0.0)
& 0.0 (0.0--0.0)
& 0.0 (0.0--0.0)
& 6.9 (5.4--9.1)
& 6.5 (3.4--9.9) \\

Local transmission
& 31.6 (26.1--46.8)
& 56.5 (41.4--67.0)
& 28.7 (25.0--35.2)
& 52.7 (41.2--60.7)
& 28.5 (19.3--32.8)
& 43.2 (30.0--48.5) \\

Trailer feed
& 6.2 (1.5--14.4)
& 7.8 (2.7--11.6)
& 2.0 (0.3--5.4)
& 2.1 (0.8--4.6)
& 12.2 (2.3--22.0)
& 17.6 (4.2--25.6) \\

Trailer pigs-market
& 0.2 (0.1--0.3)
& 0.9 (0.5--1.1)
& 0.0 (0.0--0.0)
& 0.0 (0.0--0.1)
& 0.0 (0.0--0.0)
& 0.0 (0.0--0.0) \\

Trailer pigs-farms
& 0.1 (0.0--0.1)
& 0.1 (0.0--0.1)
& 0.1 (0.1--0.3)
& 0.3 (0.1--0.4)
& 0.4 (0.1--0.6)
& 0.4 (0.2--0.5) \\

Trailer undefined
& 0.0 (0.0--0.0)
& 0.0 (0.0--0.1)
& 0.0 (0.0--0.0)
& 0.0 (0.0--0.0)
& 0.0 (0.0--0.1)
& 0.0 (0.0--0.2) \\

vehicle cab feed
& 0.4 (0.1--0.8)
& 0.2 (0.1--1.0)
& 0.1 (0.0--0.2)
& 0.1 (0.0--0.2)
& 0.5 (0.2--1.0)
& 0.3 (0.0--1.6) \\

Crew vehicle
& 0.0 (0.0--0.0)
& 0.0 (0.0--0.0)
& 0.0 (0.0--0.0)
& 0.0 (0.0--0.0)
& 0.0 (0.0--0.0)
& 0.0 (0.0--0.0) \\

vehicle cab pigs-market
& 1.1 (0.2--2.0)
& 3.7 (2.0--5.2)
& 0.0 (0.0--0.0)
& 0.0 (0.0--0.0)
& 0.0 (0.0--0.0)
& 0.0 (0.0--0.0) \\

vehicle cab pigs-farms
& 8.1 (2.7--21.7)
& 12.2 (5.1--15.4)
& 3.0 (0.6--7.2)
& 3.4 (1.5--5.5)
& 12.7 (3.8--28.8)
& 18.6 (10.0--26.4) \\

vehicle cab undefined
& 0.0 (0.0--0.0)
& 0.0 (0.0--0.0)
& 0.0 (0.0--0.0)
& 0.0 (0.0--0.0)
& 0.0 (0.0--0.0)
& 0.0 (0.0--0.0) \\

\bottomrule
\end{tabular}%
}

\vspace{2mm}
\end{table}

We defined farm PRRS and PED status using both i) observed data from the swine companies and ii) simulated disease spread over one year. Combining simulated and observed data resulted in estimated PRRS and PED prevalence of 25\% and 23\%, respectively. We then treated these farms as having positive disease status for the rerouting model.

\subsection*{Rerouting scenarios and performance}

During the simulated vehicle movement month, we observed 21,380 vehicle cab movements to farms. However, we limited the rerouting to 92\% of these vehicle cab movements, while 8\% were omitted. Similarly, we observed 11,872 trailer movements to farms; however, the rerouting strategy could only be implemented for 97\% of these vehicle cab movements, while 3\% were omitted. The main reason for movement omission during rerouting was inconsistencies between the sequence of vehicle movements and the assigned vehicle working roles. For example, a vehicle cab scheduled to visit farm A may have been classified primarily as a market vehicle and secondarily as a between-farm pig-transport vehicle. However, after visiting farm A, the observed vehicle cab moved to a feed mill rather than to another farm or slaughterhouse to deliver pigs. Some of these movement patterns may have reflected parking events or other movements unrelated to the original vehicle shipment. However, the current methodology could not fully distinguish these movement-flow inconsistencies; therefore, the rerouting strategy was limited to observed vehicle cab visits with movement sequences consistent with the assigned working roles.

\begin{figure}[H]
\centering
\includegraphics[width=0.95\textwidth]{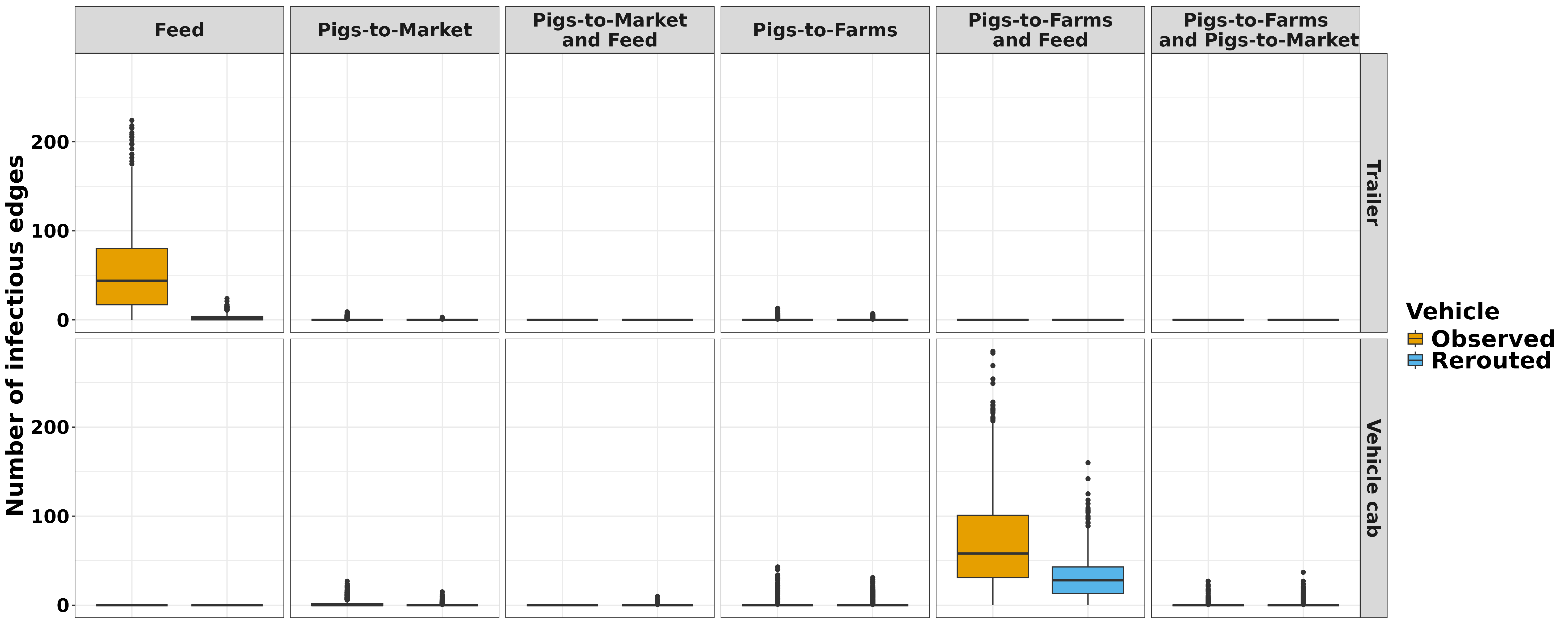}
\caption{Number of contacts from PRRS- and/or PED-infected farms to negative farms (infectious edges) for vehicle cabs and trailers for observed and rerouted vehicle movements and cleaning and disinfection enforcement.}
\label{fig:inf_contacts}
\end{figure}

Overall, the rerouting and C\&D enforcement strategy reduced contacts between PRRS- or PED-positive and negative farms (infectious edges). The median reduction in infectious edges was 97\% for feed-transport trailers and 55\% for vehicle cabs assumed to transport pigs between farms and feed. For all other trailer and vehicle-cab working roles, the median number of infectious edges was zero under both the observed and rerouted movement scenarios (Figure \ref{fig:inf_contacts}).

The rerouted and C\&D enforcement strategy increased the total distance traveled per vehicle cab by 784\%. In addition, the overall frequency of C\&D events increased by 227\% for trailers and 90\% for vehicle cabs (Supplementary Material File 1: Figure S7). Among trailers, feed-transport vehicles showed the largest increase in C\&D events, with a median increase of 1,267\% (Supplementary Material File 1: Figure S7). Among vehicle cabs, the highest C\&D event increase was observed for vehicles assumed to transport pigs to market and feed, at 1,211\%, followed by vehicle cabs transporting pigs between farms and feed, at 128\% (Supplementary Material File 1: Figure S7). Finally, because of the increased driving time, some observed scheduled shipments were delayed in the simulation due to vehicle availability. The median delay for the rerouted shipments compared with the observed was 75 minutes (IQR: 35 to 139).

\subsection*{Rerouting and enforced C\&D economic assessment}

\begin{figure}[H]
\centering
\includegraphics[width=0.8\textwidth]{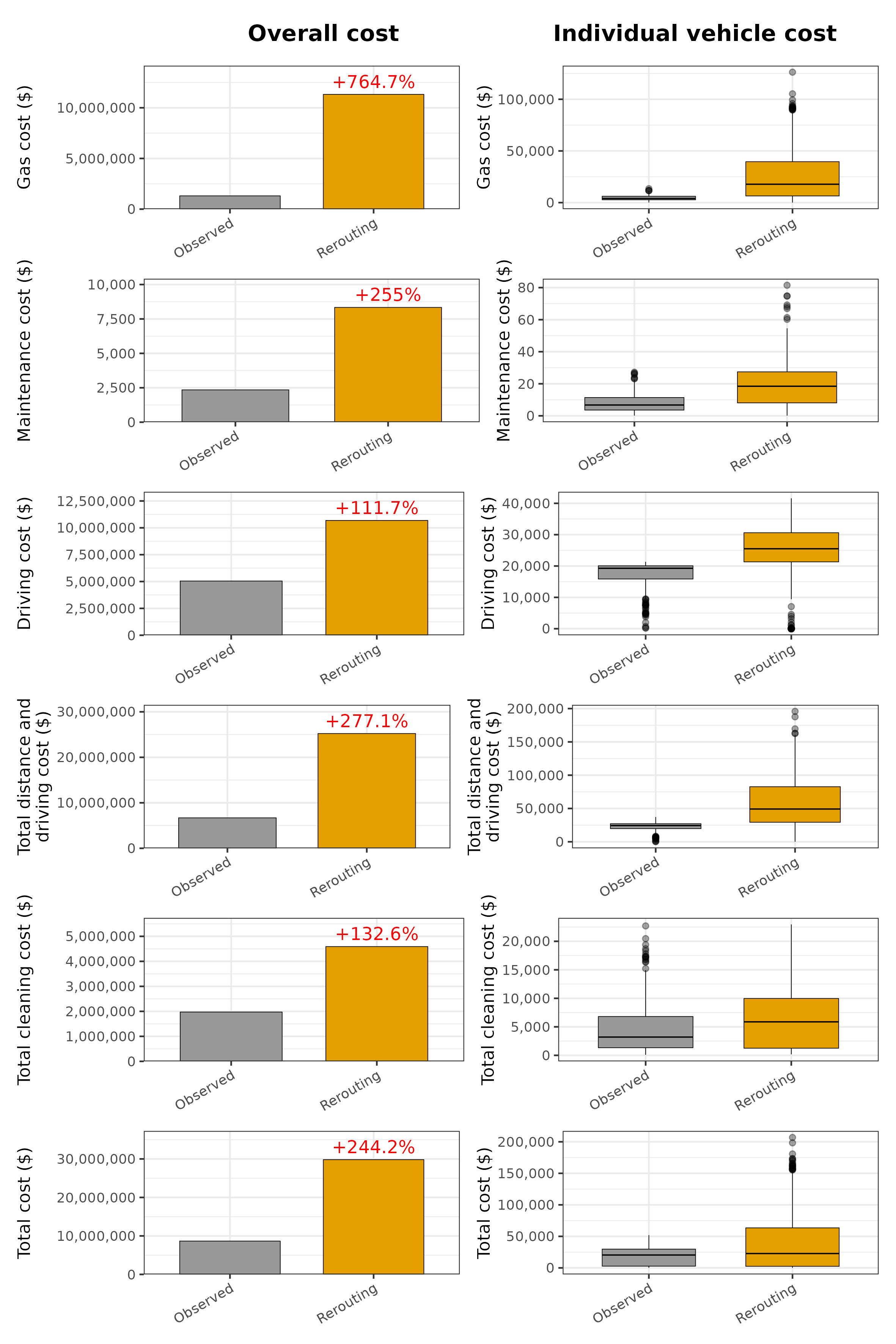}
\caption{Total cost (USD) comparison between observed and rerouted vehicles for one month of simulated vehicle cab and trailer movements. Bar plots (left column) represent the total cost across all vehicle movements, whereas box plots (right column) represent the distribution of costs per vehicle.}
\label{fig:total_cost}
\end{figure}

Compared with observed vehicle cab and trailer movements, rerouting combined with enforced C\&D after each movement increased total transportation and logistics costs by 244\%, with a median per-vehicle cost 11\% higher under the rerouting scenario (Figure \ref{fig:total_cost}). The largest increases were in fuel and driver time, which were 764\% and 111\% higher, respectively, than under the observed movement scenario. Combined, fuel, driver time, and maintenance expenses were 277\% higher under rerouting than observed, with a 102\% increase in median cost per vehicle cab (Figure \ref{fig:total_cost}).

Similarly, the total cleaning cost for vehicle cabs and trailers combined was 132\% higher under the rerouting strategy than under the observed movement scenario, with a median per-vehicle cleaning cost that was 83\% higher (Figure \ref{fig:total_cost}). Under the rerouting scenario, trailers accounted for 42\% of the total cleaning costs and vehicle cabs for 58\%. In contrast, under the observed movement scenario, trailers accounted for 30\% of cleaning costs and vehicle cabs for 70\%.

\subsection*{PRRS and PED outbreak reduction by rerouted vehicles}

\begin{figure}[H]
\centering
\includegraphics[width=0.95\textwidth]{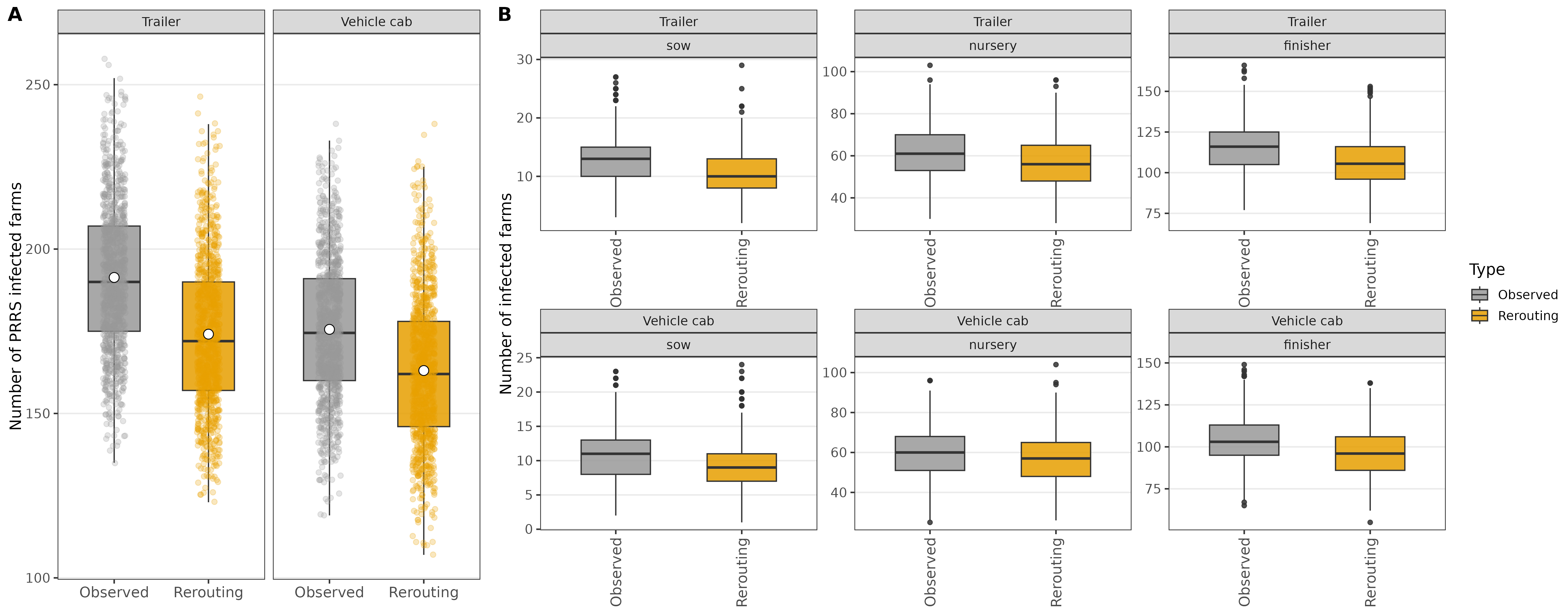}
\caption{Comparison of the number of simulated PRRS-infected farms under observed and rerouted vehicle-movement scenarios. A) Overall number of infected farms across 1,000 simulations, stratified by trailer and vehicle cab movements. B) Number of infected farms stratified by production type (sow, nursery, and finisher) and vehicle type. Boxplots show the median and interquartile range; points indicate individual simulation outcomes. The white dots in panel A indicate the mean.}
\label{fig:prrs_inf}
\end{figure}

For simulations based on trailer movements, the median number of PRRS cases decreased from 190 under the observed scenario to 172 under the rerouting scenario (p < 0.05), corresponding to a 9.5\% reduction (Figure \ref{fig:prrs_inf}). Similarly, for simulations based on vehicle cab movements, the median number of PRRS cases decreased from 174 to 162 (p < 0.05), corresponding to a 6.9\% reduction (Figure \ref{fig:prrs_inf}). When stratified by farm production type (i.e., sow, nursery, and finisher), we also observed significant differences in the median number of simulated cases between the observed and rerouted scenarios (p < 0.05) (Figure \ref{fig:prrs_inf}). For simulations based on trailer movements, the median number of PRRS cases decreased by 23\% (approximately 3 cases) in sow farms, 8.2\% (approximately 5 cases) in nursery farms, and 9\% (approximately 10 cases) in finisher farms. For simulations based on vehicle cab movements, the median number of PRRS cases decreased by 18\% (approximately 2 cases) in sow farms, 5\% (approximately 3 cases) in nursery farms, and 6.8\% (approximately 7 cases) in finisher farms.

\begin{figure}[H]
\centering
\includegraphics[width=0.95\textwidth]{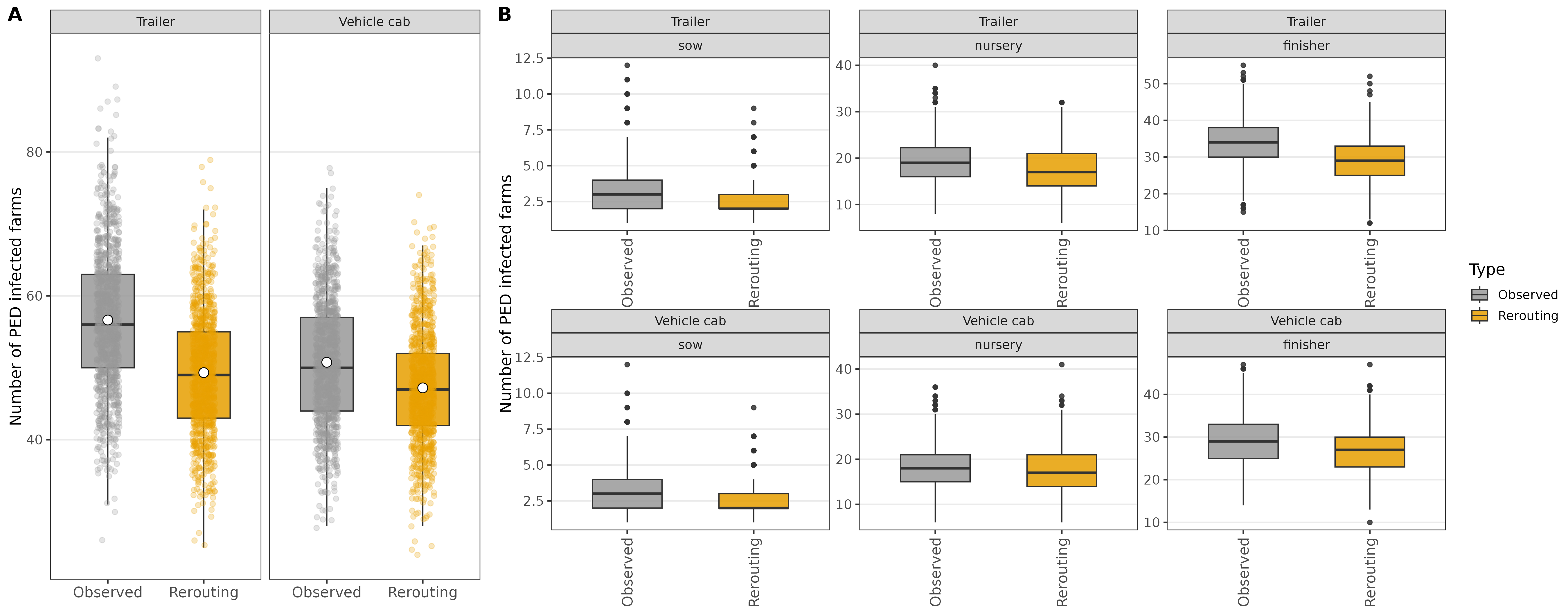}
\caption{Comparison of the number of simulated PED-infected farms under observed and rerouted vehicle-movement scenarios. A) Overall number of infected farms across 1,000 simulations, stratified by trailer and vehicle cab movements. B) Number of infected farms stratified by production type (sow, nursery, and finisher) and vehicle type. Boxplots show the median and interquartile range, with whiskers extending to 1.5 times the interquartile range; points indicate individual simulation outcomes. The white dots in panel A indicate the mean.}
\label{fig:ped_inf}
\end{figure}

For simulations based on trailer movements, the median number of PED cases decreased from 56 under the observed scenario to 49 under the rerouting scenario (p < 0.05), corresponding to a 12.5\% reduction (Figure \ref{fig:ped_inf}). Similarly, for simulations based on vehicle cab movements, the median number of PED cases decreased from 50 to 47 (p < 0.05), corresponding to a 6.0\% reduction. When stratified by farm production type (i.e., sow, nursery, and finisher), we also observed significant differences in the median number of simulated cases between the observed and rerouted scenarios (p < 0.05) (Figure \ref{fig:ped_inf}). For simulations based on trailer movements, the median number of PED cases decreased by 33\% (approximately 1 case) in sow farms, 10.5\% (approximately 2 cases) in nursery farms, and 14.7\% (approximately 5 cases) in finisher farms. For simulations based on vehicle cab movements, the median number of PED cases decreased by 33\% (approximately 1 case) in sow farms, 5.6\% (approximately 1 case) in nursery farms, and 6.9\% (approximately 2 cases) in finisher farms.

\section*{Discussion}

In this study, we evaluated a novel strategy to reduce disease spread associated with vehicle cab and trailer movements by rerouting farm visits over a one-month period to assess its impact using a disease transmission model. Our results suggest that disease spread in the study region was driven primarily by animal movements between farms and local transmission (Table \ref{tab:transmission_contribution}), followed by vehicle cab movements (0\% to 18\%) and trailer movements (0\% to 17\%). The rerouting and enforced C\&D strategy reduced contact frequency between infected and non-infected farms, with reductions of up to 55\% for vehicle cabs and 97\% for trailers. In addition, this strategy decreased the number of infected farms in the simulated PRRS and PED transmission dynamics. Compared with the observed movement scenarios, the median number of simulated cases decreased by approximately 6 to 9\% for PRRS and 6 to 12\% for PED (p < 0.05), with sow, nursery, and finisher farms showing significantly lower median case numbers under the rerouting scenario (p < 0.05). For example, sow farms experienced a median reduction of approximately 1 to 3 cases if vehicles were rerouted for one month for both diseases (p < 0.05). However, when implementation costs were considered, rerouting combined with enforced C\&D between every new shipment increased total costs by nearly \$20 million USD over the one-month period of evaluated movements, representing a 244\% increase relative to the observed scenario. Given that a PRRS or PED outbreak in a sow farm has been estimated to result in losses of approximately \$500,000 to \$1 million USD \citep{fleming_enhancing_2025, osemeke_economic_2025, weng_economic_2016}, the economic justification for broad implementation of this strategy may be limited in the short term. Nevertheless, implementation may be more justifiable when considering its potential to reduce regional or future control of PRRS and PED elimination over longer time horizons, if such a strategy is implemented along with other known therapeutic disease elimination strategies. Overall, vehicle rerouting combined with mandatory C\&D reduced vehicle-associated transmission risk contacts and the number of simulated infections, but its short-term epidemiological benefits were relatively modest compared with the substantial implementation costs.

In our previous study, we highlighted the potential benefits of rerouting combined with enforced C\&D, including reducing contacts between infected and non-infected farms and limiting contacts between network communities \citep{galvis_mitigating_2025}. These benefits are valuable for disease prevention and surveillance, particularly for diseases targeted for control or eradication. However, the direct contribution of rerouting to reducing disease spread remained to be evaluated \citep{galvis_mitigating_2025}. In the present study, we observed similar patterns, with rerouting reducing contacts between infected and non-infected farms primarily among vehicles transporting feed. This effect was less evident for other vehicle roles, such as vehicles transporting pigs between farms or to markets. This difference may reflect the higher frequency of C\&D events and the movement restrictions already implemented by companies for pig-transport vehicles \citep{galvis_mitigating_2025}. In addition, our transmission model indicated that vehicle cab and trailer movements made a relatively small contribution to overall PRRS and PED transmission (Supplementary Material File 1: Figures S5 and S6). Therefore, even if the rerouting strategy were fully effective in preventing vehicle-mediated transmission, the direct reduction in cases over a short period, such as one month, would likely be limited. However, the epidemiological importance of vehicle movements may extend beyond their direct contribution to transmission. Vehicles can introduce pathogens into farms that are less likely to be reached through pig movements or local transmission and can disseminate pathogens over relatively long distances \citep{galvis_descriptive_2026, galvis_multi-network_2026}. Once introduced, these newly infected farms may subsequently contribute to further spread through higher-contribution transmission routes, such as animal movements or local transmission \citep{galvis_modeling_2022, galvis_modelling_2022}. In this vein, vehicle movements may facilitate the geographic expansion of infection pathogens, introduce pathogens into previously unaffected areas, or help maintain endemic transmission within affected regions. One of the main strengths of the short-term rerouting strategy is therefore its potential to reduce the epidemiological connectivity generated by vehicle movements and limit opportunities for long-distance pathogen dissemination \citep{galvis_mitigating_2025}. Although the number of cases prevented during the one-month simulation period was limited, preventing infections in epidemiologically important production sites, such as sow farms, could have greater consequences over longer time horizons \citep{cardenas_analyzing_2024, passafaro_network_2020}. Avoiding even a small number of introductions into these farms may reduce subsequent downstream transmission and associated economic losses. Nevertheless, as a standalone intervention, vehicle rerouting combined with enforced C\&D is unlikely to substantially reduce the spread of endemic diseases such as PRRS and PED. Interventions targeting transmission routes with larger relative contributions, particularly pig movements between farms and local transmission between neighboring farms, are likely to produce greater epidemiological benefits over shorter time periods \citep{cardenas_analyzing_2024, passafaro_network_2020, vanderwaal_role_2018, alvarez_spatial_2016, sanchez_spatiotemporal_2023}.

The high implementation cost was a major limitation of our rerouting with C\&D enforcement strategy between every new shipment or load. However, rerouting itself, through the reorganization of vehicle–farm contacts, does not necessarily increase operational costs. Instead, most of the additional costs were related to visits to C\&D stations after each movement, which required drivers to travel longer distances, increased driving time and fuel consumption, and generated additional cleaning-related expenses (Figure \ref{fig:total_cost}). We did not evaluate a scenario without enforced C\&D, mainly because the current methodology used to simulate vehicle movement flows required defined starting and ending locations. Therefore, we assumed that each simulated vehicle shipment ended at a C\&D station, where the vehicle was cleaned and subsequently parked. This limitation could be addressed in future studies by collecting the geographic locations of parking areas used by vehicle fleets and using these locations, rather than C\&D stations, as the endpoints of simulated shipment flows. In addition, future implementations could incorporate greater flexibility in the frequency of C\&D events, particularly for feed vehicles. Rather than requiring C\&D after every movement, time- or risk-based cleaning rules could be evaluated to maintain the epidemiological benefits of increased C\&D frequency while reducing operational costs to levels that may provide a more favorable economic balance for swine production companies.

\subsection*{Limitations and further remarks}

Among the study limitations, our methodology depended on the availability of facility-location data, including farms, feed mills, C\&D stations, and slaughterhouses, which were cross-referenced with vehicle GPS data. Missing facility locations may have led to underestimating the number of facilities visited by vehicles and, consequently, affected the reconstructed vehicle movement flows evaluated in this study. Although the participating companies indicated that the facility-location data provided coverage of their operations, third-party locations such as truck-washer visits could have occurred. In addition, we assumed that vehicles parked at C\&D stations after completing cleaning, which may be a normal procedure for some vehicle, but not for all. Companies may use different designated parking areas for vehicle cabs and trailers, and the rules determining which vehicles use each parking location should be incorporated in future iterations of this methodology. We also used the perimeter areas of feed mills, C\&D stations, and slaughterhouses to identify vehicle contacts with these facilities; however, not all GPS contacts within these perimeters necessarily represented shipment-related activities. Some contacts may have corresponded to parking areas or other vehicle movement events. Thus, more detailed information on facility layout and vehicle activity within these locations would improve the ability to distinguish shipment-related movements from parking or other non-shipment events.

We calibrated our transmission model using reported data from swine companies, which provided robustness in fitting the temporal and spatial distribution of PRRS and PED cases. However, company surveillance is imperfect \citep{mshmp_prrs_2025}, particularly in downstream farms such as nurseries and finishers, where cases may be underreported \citep{galvis_modeling_2022, galvis_modelling_2022}. Therefore, although our model provides a useful estimate of transmission dynamics in the study region, the results should be interpreted with caution.

The vehicle rerouting score we used could be utilized as a decision-support tool to assess the epidemiological risk associated with scheduled vehicle movements (Supplementary Material File 3). Specifically, the score could help identify movements with the potential to create infectious links between farms and inform decisions about whether a particular vehicle should be assigned to a shipment or whether C\&D should be performed before subsequent visits to reduce transmission risk. Swine production companies that already track vehicles with GPS could incorporate rerouting into routine transportation management, requiring relatively limited additional implementation costs. The transportation management would still decide which vehicle completes a given delivery, supported by the estimated vehicle rerouting score.

\section*{Conclusion}

Reorganizing vehicle routing, including the need for C\&D after each movement, provided epidemiological benefits by reducing simulated PRRS and PED transmission. However, the strategy also presented logistical and economic limitations, particularly because mandatory C\&D substantially increased transportation-related costs, with an estimated 244\% increase over the one-month implementation period. Rerouting alone may therefore represent a more feasible and economically sustainable strategy to strengthen disease surveillance and reduce potentially infectious contacts between farms. In addition, given the relatively low contribution of vehicle movements to overall PRRS and PED transmission, producers should not expect substantial short-term epidemiological benefits from rerouting. This strategy may provide greater benefits over longer time horizons because of the epidemiological role of vehicles in connecting distant farms and potentially introducing pathogens into new areas. For swine production companies that already collect vehicle GPS data, rerouting could be incorporated as a practical decision-support tool with relatively limited additional implementation costs. The vehicle rerouting methodology could help transportation coordinators evaluate infection risk associated with scheduled movements, select vehicles for specific shipments, and identify situations in which C\&D may be warranted to reduce transmission risk in subsequent vehicle movements.

\section*{Acknowledgments}

The authors acknowledge the participating companies for their collaboration.

\section*{Authors’ contributions}

\section*{Funding statement}
This study was funded by the Swine Health Information Center 24-096 SHIC).

\section*{Data Availability Statement}		
The data supporting this study's findings are not publicly available and are protected by confidential agreements; therefore, they are not available.

\bibliographystyle{elsarticle-harv}
\bibliography{mybibliography}

\end{document}